\documentclass[aps,pra,groupedaddress,superscriptaddress,twocolumn,10pt,longbibliography,nofootinbib]{revtex4-2}
\pdfoutput=1 
\usepackage[utf8]{inputenc}
\usepackage{hyperref}
\usepackage{graphicx}
\usepackage{orcidlink}
\usepackage{booktabs}
\usepackage{tabularx}
\usepackage{cancel}

\usepackage{siunitx}

\usepackage{soul} 
\usepackage[normalem]{ulem}
\usepackage{amssymb}
\usepackage{physics}
\usepackage{hyperref}
\DeclareSIUnit\bohr{\text{\ensuremath{a_\textup{0}}}}

\begin{document}

\title{Control of alignment and orientation of Rydberg molecules}

\author{Richard Blättner\orcidlink{0009-0004-4667-821X}}
\affiliation{Department of Physics and Research Center OPTIMAS, Rheinland-Pfälzische Technische Universität Kaiserslautern-Landau, 67663 Kaiserslautern, Germany}

\author{Leon Ringelstein\orcidlink{0009-0002-0937-7747}}
\affiliation{Department of Physics and Research Center OPTIMAS, Rheinland-Pfälzische Technische Universität Kaiserslautern-Landau, 67663 Kaiserslautern, Germany}

\author{Markus Exner\orcidlink{0009-0005-8290-7371}}
\affiliation{Department of Physics and Research Center OPTIMAS, Rheinland-Pfälzische Technische Universität Kaiserslautern-Landau, 67663 Kaiserslautern, Germany}

\author{Herwig Ott\orcidlink{0000-0002-3155-2719}}
\thanks{Corresponding author: ott@physik.uni-kl.de}
\affiliation{Department of Physics and Research Center OPTIMAS, Rheinland-Pfälzische Technische Universität Kaiserslautern-Landau, 67663 Kaiserslautern, Germany}

\date{\today}

\begin{abstract}
We investigate the alignment and orientation of ultralong-range trilobite Rydberg molecules in weak external electric fields. Due to their large permanent electric dipole moments, these molecules exhibit pronounced angular localization even at electric field strengths of only a few volts per meter. We spectroscopically probe their angular distributions by exploiting state-changing collisions, which convert the molecular internuclear axis into a corresponding momentum distribution. We compare our observations with a rigid-rotor model that accounts for the formation of pendular states, the finite temperature of the atomic sample and the momentum redistribution during state-changing collisions. The calculated distributions are in good agreement with the experimental results. Our findings demonstrate the control of molecular alignment and orientation through weak electric fields and spectroscopic state selection.
\end{abstract}

\maketitle
In 1970 von Meyenn studied the interaction between a dipolar rigid rotor and an electric field \cite{von_meyenn_rotation_1970}. A pendular motion is expected if the interaction strength given by the product of the dipole moment $\vec{d}$ and the electric field $\vec{F}$ exceeds the rotational energy of the rotor. Conventional dipolar molecules at room temperature require electric fields of several \si{\mega\volt\per\centi\meter} to enter this regime \cite{brooks_reactions_1976}. With the emergence of rotational cooling techniques experimentalists were able to overcome these difficulties \cite{loesch_brute_1990, friedrich_possibility_1991, friedrich_spatial_1991, slenczka_determination_1994, slenczka_electric_1998, friedrich_optical_1993} and it was shown that in principle any dipolar molecule could be oriented in an electric field as long as its rotational temperature is small enough. Molecular alignment can be achieved using laser fields either by absorption of plane polarized light \cite{zare_optical_1982, loesch_steric_1994}, or via all optical alignment \cite{qi_autler-townes_1999, larsen_three_2000}. For all optical alignment it was demonstrated that rotating the polarization axis forces the alignment of a molecule to follow adiabatically. This was used to build so called optical centrifuges \cite{karczmarek_optical_1999, villeneuve_forced_2000}.

In the case of ultralong-range Rydberg molecules, alignment and orientation can be accessed in a completely different parameter range. This peculiar type of molecules consists of a Rydberg atom and a ground state atom bound by the scattering interaction between them \cite{greene_creation_2000}. Although they are often homonuclear molecules they can have a permanent electric dipole moment due to the distinguishability of the Rydberg electron and the electron of the ground state atom \cite{li_homonuclear_2011}. The so called high-$l$ Rydberg molecules are an important subclass, which are formed by the coupling of high angular momentum Rydberg states \cite{greene_creation_2000} and which exhibit permanent electric dipole moments up to the kilo-Debye range \cite{greene_creation_2000, althon_exploring_2023, exner_observation_2026, niederprum_observation_2016, li_homonuclear_2011, booth_production_2015}. This makes orientation and alignment possible at electric fields of mV/cm. At the same time, the ultracold environment, in which Rydberg molecules are typically created through photoassociation, reduces their rotational energy to a minimum. This way, the excitation of pendular states with butterfly Rydberg molecules was realized \cite{niederprum_observation_2016}, long-range Rydberg-atom-ion molecules have been used to demonstrate orientation and wavepacket dynamics \cite{zou_observation_2023} and the alignment of Rydberg molecules has been demonstrated using magnetic fields \cite{krupp_alignment_2014}. \\

In this work, we study molecular alignment and orientation of trilobite Rydberg molecules directly in real space using a reaction microscope. To this end, we employ a decay mechanism of long-range Rydberg molecules called state-changing collisions \cite{geppert_diffusive-like_2021, schlagmuller_ultracold_2016}. Such a collision takes place between a Rydberg atom and a ground state atom which enters the wave function of the Rydberg electron \cite{geppert_diffusive-like_2021}. The outcome of such a collision is either the formation of a Rb$_2^+$ molecular ion via  associative ionization or a transition of the Rydberg electron into a lower-lying Rydberg state (state-changing collision). In the latter case, the release energy is split in equal portions between the Rydberg atom and the ground state atom \cite{geppert_diffusive-like_2021}. Our momentum spectrometer allows us to distinguish the different collision channels. We find that the collision dynamics preserve the molecular angular localization and can therefore be used to visualize molecular alignment directly on the detector of our reaction microscope. We demonstrate control of alignment and orientation both spectroscopically and by changing the direction of the applied electric field. The measurements are then compared to numerical simulations, where we find quantitative agreement. \\
\begin{figure}[t]
    \centering
    \includegraphics[width=1.0\linewidth]{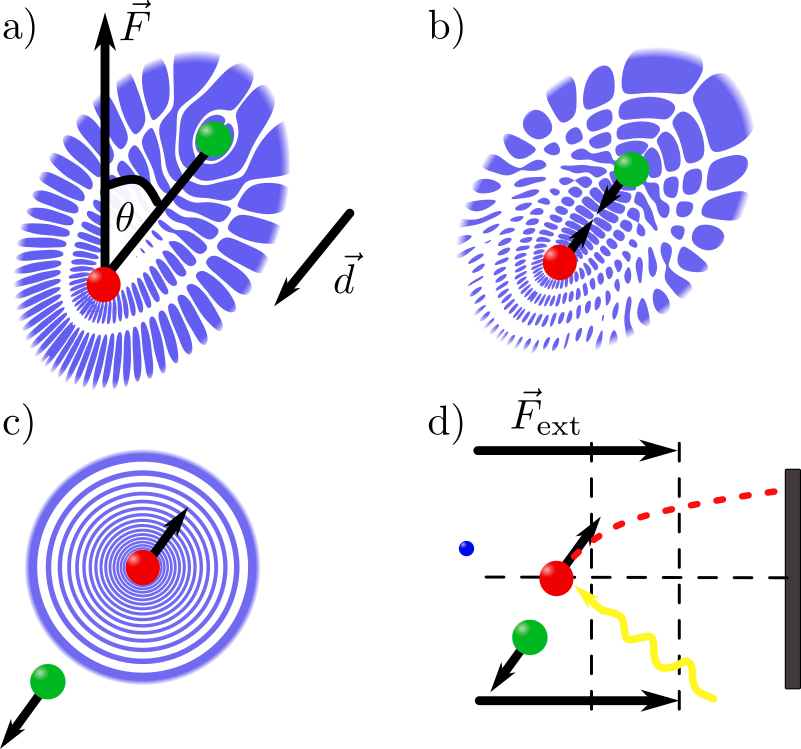}
    \caption{Measurement scheme. a) A trilobite Rydberg molecule is created by three-photon photoassociation. The electric dipole moment $\vec{d}$, which is parallel to the internuclear axis is oriented at an angle $\theta$  with respect to the electric field $\vec{F}$. b) Internal molecular decay induces a state-changing collision in which the two nuclei approach and separate again. c) After the collision, the Rydberg atom is in a lower-lying electronic state and separates from the ground state atom. d) The Rydberg atom is ionized by a CO$_2$-laser and the positive ion is guided towards the space- and time-resolved multi channel plate detector by the extraction fields $\vec{F}_{ext}$.}
    \label{fig:orientation-measurement-scheme}
\end{figure}
Our experimental setup is an improved version of that described in reference \cite{geppert_diffusive-like_2021}. The experiment starts with a cloud of $^{87}$Rb atoms in a crossed beam dipole trap operating at $\lambda_{DT}=\SI{1064}{\nano\meter}$. The cloud has a temperature of $T=\SI{40}{\micro\kelvin}$ and the atoms are in the $5S_{1/2}\,F=1$ state. We use a three-photon excitation scheme ($5S_{1/2}\rightarrow5P_{3/2}\rightarrow5D_{5/2}\rightarrow nF_{7/2}$) with the  respective laser wavelengths $\lambda_1=\SI{780}{\nano\meter}$, $\lambda_2=\SI{776}{\nano\meter}$ and $\lambda_3=\SI{1270}{\nano\meter}$ to excite trilobite Rydberg molecules. The photoassociation laser pulse has a duration of \SI{3}{\micro\second} and is followed by a \SI{1}{\micro\second} CO$_2$-laser pulse that ionizes the Rydberg atom. The created ions are guided towards a space- and time-resolved multi channel plate detector using electric fields that are switched on simultaneously to the ionization pulse. The sequence of excitation and photoionization is repeated $2500$ times before a new sample cloud of $^{87}$Rb atoms is prepared. The dipole trap laser is turned off during photoassociation and ionization. Our reaction microscope uses a Wiley-McLaren field configuration \cite{wiley_time--flight_1955} that allows us to measure the three dimensional momentum of the Rydberg atom prior to its ionization. The fields are applied using individually contacted ring-shaped copper electrodes centered around a spectrometer arm. To apply or compensate electric fields in the transversal direction four additional electrodes are centered around the region where the atomic cloud is located. To switch and control the field along the spectrometer axis the two innermost copper electrodes are used. Figure \ref{fig:orientation-measurement-scheme} illustrates the measurement scheme.

\begin{figure}[t]
    \centering
    \includegraphics[width=1.0\linewidth]{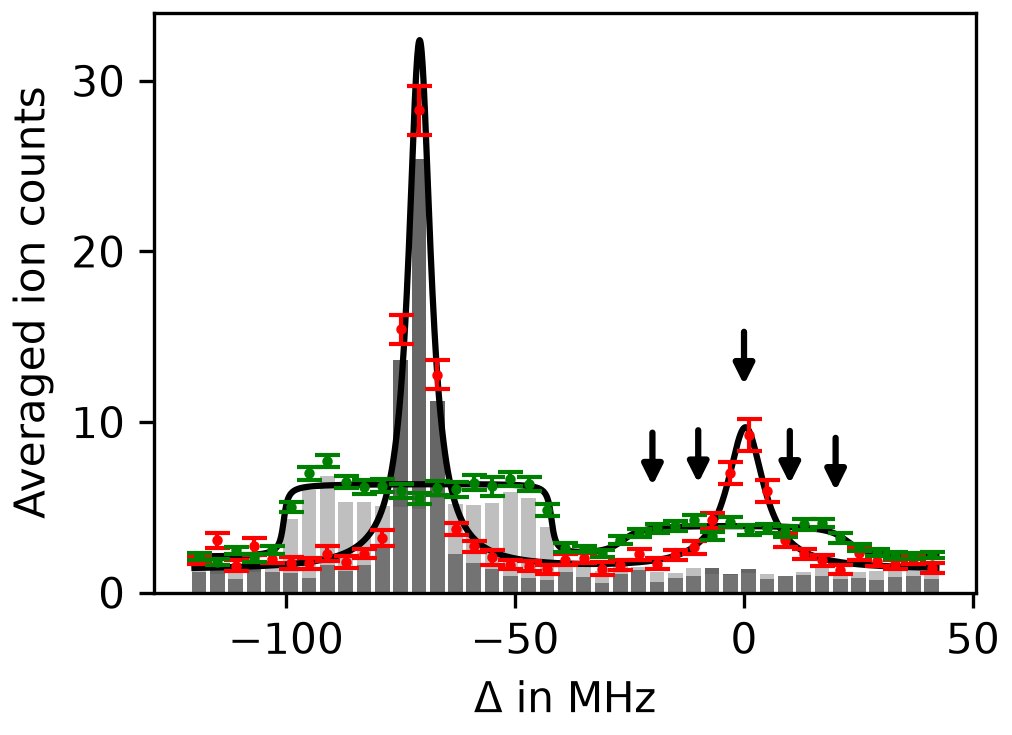}
    \caption{Spectroscopy of the trilobite Rydberg molecules. Measured average Rb$^+$-ion count rate as a function of laser detuning for two selected trilobite molecules located at $\SI{10.5}{\giga\hertz}$ red detuned from the atomic $25F_{7/2}$ state. The laser detuning is defined with respect to the center of the rightmost peak. The red (green) points show the signal for an electric field $F=\SI{0}{\volt\per\meter}$ ($F=\SI{2.7}{\volt\per\meter}$) where the dark (light) gray bars indicate the respective number of ions arriving at the center of the detector. The red points are fitted using the sum of two Lorentzian distributions and the green points are fitted by two functions that are the convolution of a Lorentzian distribution with a step function. The five arrows show the chosen detunings for the measurement presented in Fig.\,\ref{fig:experiment-theory}.}
    \label{fig:spectrum}
\end{figure}
Our approach requires a molecular state with a high state-changing collision rate \cite{exner_high_2025} as only those collisions yield usable events. To this end, we chose a trilobite state located at $\SI{10.5}{\giga\hertz}$ below the atomic $25F_{7/2}$ state. Figure \ref{fig:spectrum} shows spectroscopic data of the respective molecular states without and with applied electric field.

The dark gray bars show the portion of ions that arrive at the center of the detector. These ions originate from atoms that had zero momentum prior to their ionization and therefore have not undergone a state-changing collision. Only the peak on the right at zero detuning has a substantial amount of state-changing collisions. For an applied electric field of $F=\SI{2.7}{\volt\per\meter}$, the spectroscopic line significantly broadens (green data in figure \ref{fig:spectrum}) due to the interaction of the dipole moment with the electric field. The chosen trilobite molecular state therefore combines a high rate for state-changing collisions and a large permanent electric dipole moment.
\footnote{In previous works \cite{exner_high_2025, srikumar_vibrationally_2025} we have shown that both peaks belong to trilobite states that stem from the hydrogenic manifold $n=25$ and are therefore expected to have a large permanent electric dipole moment.} \\
\begin{figure}[t]
    \centering
    \includegraphics[width=1.0\linewidth]{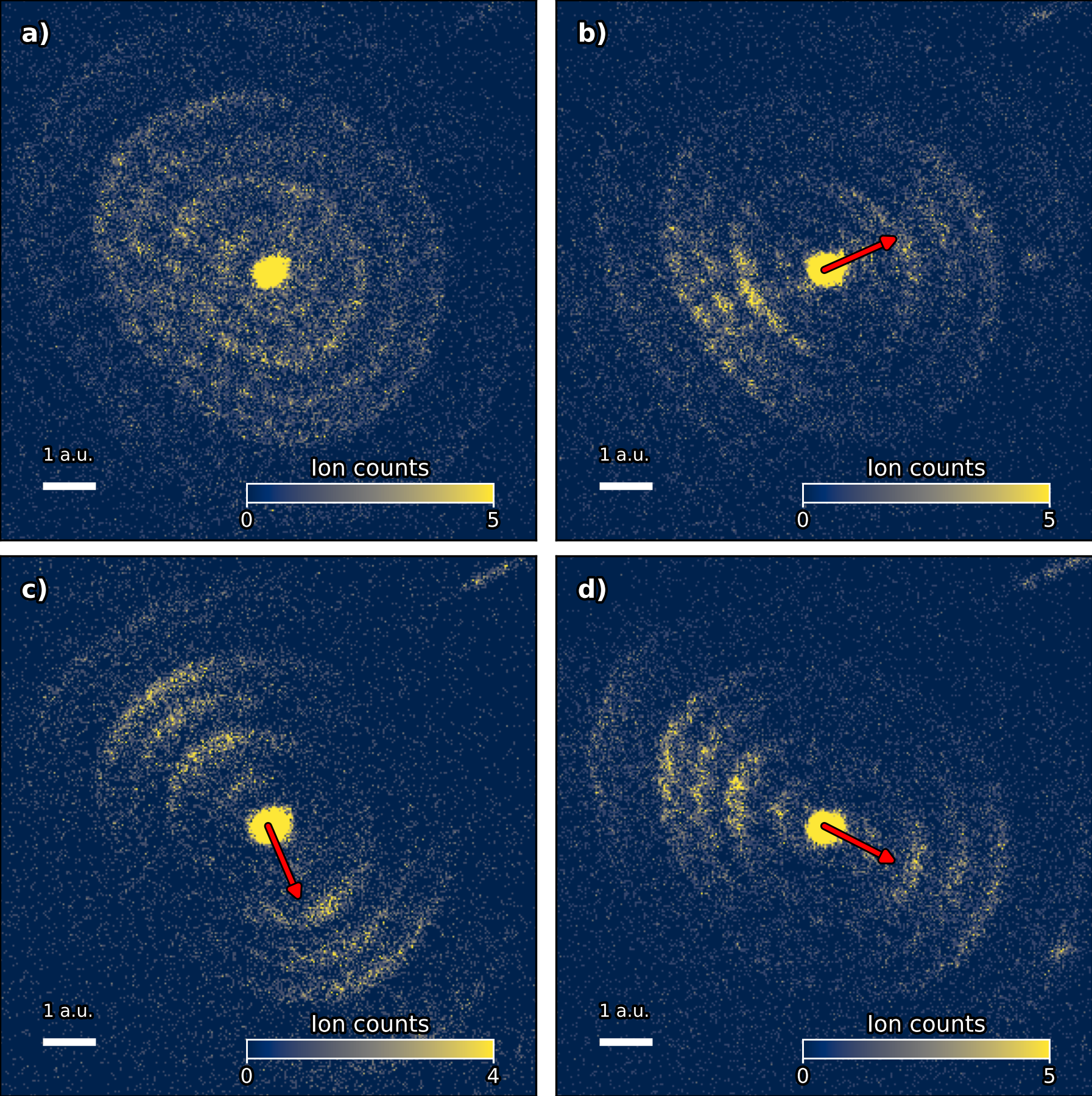}
    \caption{Molecular alignment. a) Momentum distribution for vanishing electric field. The laser detuning was set to $\Delta=0$ with respect to the peak shown in figure \ref{fig:spectrum}.  b)-d) Momentum distribution for an electric field of $\SI{2.7}{\volt\per\meter}$ applied in three different directions indicated by the red arrows. The laser detuning was set to $\Delta=\SI{-20}{\mega\hertz}$. The white bar indicates one atomic unit of momentum. The ring structures belong to the transitions (from innermost to outermost) $25Hy\rightarrow28S$, $25Hy\rightarrow26D$, $25Hy\rightarrow27P$, $25Hy\rightarrow24Hy$, $25Hy\rightarrow23Hy$. }
    \label{fig:change-field}
\end{figure}
We start the characterization of the alignment by establishing a reference momentum distribution in the absence of any electric field. Figure \ref{fig:change-field} a) shows the accumulated detector image for $F=0$ and $\Delta=0$. As the initial distribution of the molecular orientation is isotropic (there is no preferred direction), we observe concentric ring structures. Every ring corresponds to a transition of the Rydberg electron to a lower-lying Rydberg state as a result of a state-changing collision \cite{geppert_diffusive-like_2021}. To observe alignment, we apply an electric field of $F=\SI{2.7}{\volt\per\meter}$ in three different directions perpendicular to the spectrometer axis. The Rydberg laser is set to a detuning of $\Delta=\SI{-20}{\mega\hertz}$, where the electric dipole points antiparallel to the field direction. Figure \ref{fig:change-field} shows the accumulated detector images for these experimental settings [b)-d)]. In each plot, the red arrows indicate the direction of the electric field, which is measured via an independent method using the time of flight of ions. In all displayed cases, the ring-like structure remains visible, but in the case of an applied field, the detector images show a bunching of ion counts along the axis of the applied field. This is a direct demonstration of molecular alignment at an electric field level of a few mV/cm.\\
\begin{figure*}[t]
    \centering
    \includegraphics[width=1.0\linewidth]{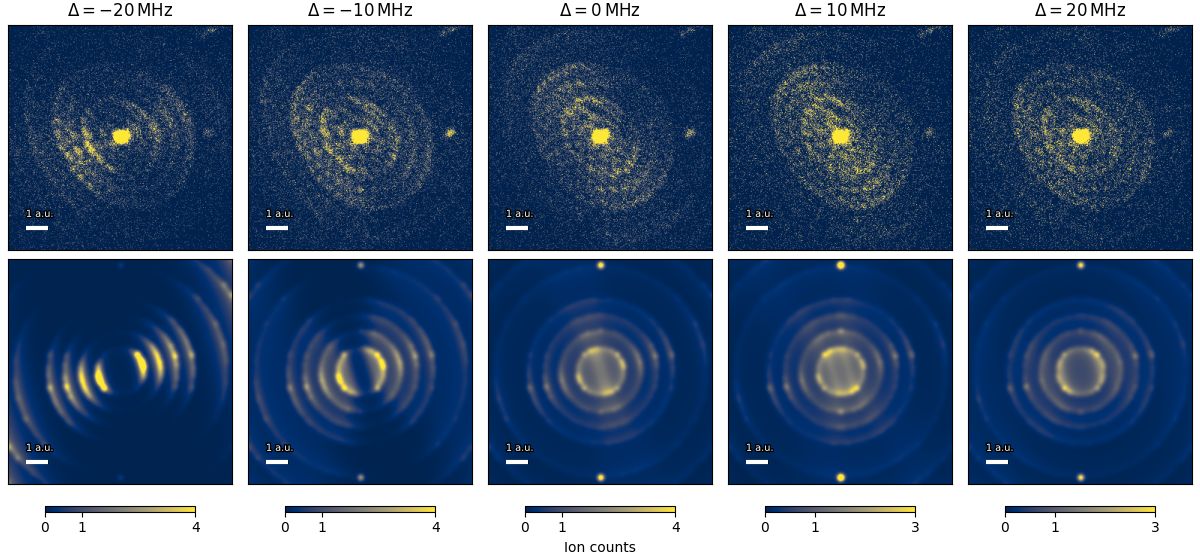}
    \caption{Momentum spectroscopy of pendular states. The upper row shows the momentum distribution for five different detunings as shown in figure \ref{fig:spectrum}. Each image is the sum over 100 experimental sequences. The lower row shows the corresponding simulated momentum distributions, normalized to the experimental ion count (ions at the detector center were excluded). The white bar indicates one atomic unit of momentum. The electric field vector points in the direction displayed in figure \ref{fig:change-field} b). }
    \label{fig:experiment-theory}
\end{figure*}
To quantify the alignment and to assess whether we also can infer orientation from our data, we simulate our system with a rigid rotor model. To this end, we consider the Hamiltonian $\hat{H}=\frac{\hat{L}^2}{2I} - \vec{d}\cdot\vec{F}$, where $\hat{L}$ is the angular momentum operator and $I=\mu R^2$ is the molecules moment of inertia with the reduced mass $\mu$ and the internuclear distance $R$ of the molecule. The permanent electric dipole moment is denoted by $\vec{d}$ and the electric field by $\vec{F}$. Diagonalization of the above Hamiltonian results in pendular states \cite{von_meyenn_rotation_1970}, which can be expressed in terms of spherical harmonics $Y^m_l$
\begin{equation}
    \psi_{\nu,m}(\theta,\phi)=\sum^{\infty}_{l=0}c_{l,m}Y^m_l(\theta,\phi)
\end{equation}
with the coefficients $c_{l,m}$ obtained from the diagonalization. Note that the interaction $-\vec{d}\cdot\vec{F}=-dF\cos\theta$ depends only on the polar angle $\theta$ causing $m$ to remain a good quantum number. An individual pendular state cannot be spectroscopically resolved due to the small rotational constant $B=h\times\SI{47}{\kilo\hertz}$. 
We therefore sum over an ensemble of pendular states in the vicinity of the respective detuning $\Delta$ weighting each of them with a Lorentzian distribution $d(E_{\nu,m})=\frac{1}{\pi}\cdot\frac{\gamma}{\gamma^2+(E_{\nu,m}-\Delta)^2}$ with $2\gamma=\SI{5}{\mega\hertz}$, corresponding to our estimated experimental resolution. 

To model the initial rotational state distribution, we consider a finite temperature $T$. If a Rydberg molecule of bondlength $R$ is formed via photoassociation from a cloud of atoms, the angular momentum $L$ at this particular internuclear distance follows a Rayleigh distribution $p(L)=\frac{L}{\mu R^2 k_B T} \exp\left[ -\frac{L^2}{2\mu R^2k_B T} \right]$. Integration of the distribution from $\hbar l$ to $\hbar (l+1)$ yields the probability distribution for the angular momentum
\begin{equation}
    P_l(T)=\exp\left[ \frac{\hbar^2l^2}{2\mu R^2k_BT} \right] - \exp\left[ -\frac{\hbar^2(l+1)^2}{2\mu R^2k_BT} \right].
\end{equation}

Together with the Franck Condon overlap $\langle l,m|\nu,m\rangle=c_{l,m}$ and the assumption that every possible $m$-state is equally likely to be occupied we arrive at the additional weighting factor for each pendular state $f_{\nu,m}=\sum_{l=|m|}^\infty {|c_{l,m}|}^2 \frac{P_l(T)}{2l+1}$.\\
In order to simulate the observed detector images, we take three more steps: (i) We project the angular distribution onto a sphere whose radius corresponds to the momentum transfer of the respective state-changing collision. The state-changing collision is modeled as a central collision with one distinctive feature, namely that due to tunneling of the outer electron of the ground state atom at short internuclear distances the Rydberg atom and the ground state atoms can swap positions \cite{geppert_diffusive-like_2021}. This effectively mirrors the calculated angular distribution in the origin. (ii) For each ring in the detector image, we replicate a sphere with the appropriate radius and signal strength. (iii) We finally project the three-dimensional distribution onto the 2D detector plane and apply a Gaussian filter of a few pixels to take the finite detector resolution into account. The distribution is then normalized to the measured number of ions. \\

In figure \ref{fig:experiment-theory}, we show a systematic study of the alignment for different detunings of the excitation laser (see figure \ref{fig:spectrum}) and compare the experimentally measured momentum distribution with the simulated one. Changing the detuning directly affects the composition of the excited pendular states and the resulting momentum distribution of the Rydberg atoms. At $\Delta=\SI{-20}{\mega\hertz}$ both experiment and simulation show strong alignment along the electric field axis and qualitative agreement. Weaker signs of alignment are visible at $\Delta=\SI{-10}{\mega\hertz}$. For $\Delta=0$ and $\Delta=\SI{10}{\mega\hertz}$ both experiment and simulation show a clearly noticeable increase of the momentum distribution perpendicular to the electric field axis. This is to be expected, as pendular states at higher energies have the largest probability contribution at the classical turning points. At a detuning of $\Delta=0$ the turning points lie in the plane perpendicular to the electric field. For an even higher detuning of $\Delta=\SI{20}{\mega\hertz}$ the momentum distribution becomes isotropic, indicating the transition from pendular states to freely rotating molecules. Throughout the sequence, experiment and simulation show good agreement.

Alignment and orientation describe different degrees of angular order of molecules. Alignment refers to a preferential direction of the molecular axis along a space-fixed axis, regardless of which end points where. It is quantified by $\langle\cos^2\theta\rangle$. Orientation additionally fixes a head-versus-tail direction, thus breaking the inversion symmetry. It is characterized by $\langle\cos\theta\rangle$. Due to the strong asymmetry of the trilobite Rydberg molecules (figure \ref{fig:orientation-measurement-scheme}) and the vanishing exchange energy between the two electrons, one expects immediate orientation in an arbitrarily weak electric field. However, the swapping process within a state-changing collision removes this information. The detector images therefore only give direct access to the alignment of the molecules.

\begin{figure}[t]
    \centering
    \includegraphics[width=1.0\linewidth]{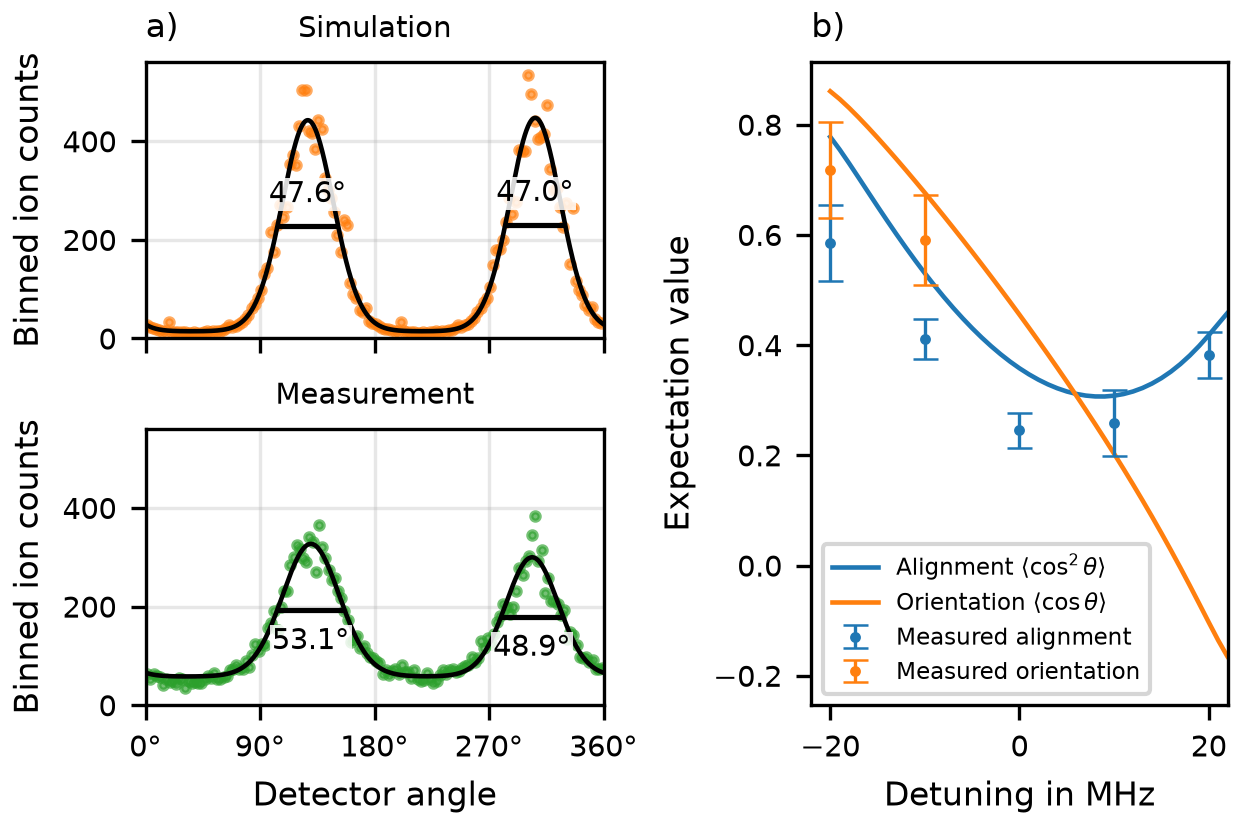}
    \caption{a) Comparision between experiment and simulation in the detector plane. Binned ion counts as a function of the detector angle for the calculated detector image ($\Delta=\SI{-20}{\mega\hertz}$) (orange) and for the measured distribution shown in figure \ref{fig:change-field} c) (green). The binning was done in $2.5^\circ$-steps and the ions that arrived at the center of the detector have been ignored. The black lines are fits with two von Mises distributions and an offset (see text). The full width half maximum of each individual peak is indicated. b) Alignment $\langle \cos^2 \theta \rangle$ (blue) and orientation $\langle \cos \theta \rangle$ (orange) as a function of the laser detuning. Simulation is shows as solid lines, experimental values are shown as points.
   The error bars show the standard deviation.}
    \label{fig:alignment-orientation}
\end{figure}

To quantify this, we first compare experiment and simulation in the detector plane (see figures \ref{fig:change-field} and \ref{fig:experiment-theory}). The corresponding angular distributions $f(\eta)$ are displayed in figure \ref{fig:alignment-orientation} a), where $\eta$ is the polar angle in the detector plane. We fit both distributions with a sum of two von Mises functions \cite{von_mises_uber_1918} (periodic normal distribution) and an offset to take a homegeneous detector background into account. 

To transform the detector plane angle $\eta$ into the polar angle $\theta$, we follow the inverse projection approach of Kloza and Elliott \cite{kloza_inverse_2023}, assuming cylindrical symmetry of the molecular axis distribution around the alignment axis. This procedure yields a weighting function \(w(\eta)\) that allows us to determine the three-dimensional alignment parameter $\langle\cos^2\theta\rangle$ directly from the measured two-dimensional angular distribution $f(\eta)$. The weighting function is given by $w(\eta)=\cos^2\eta [1-\sin(\eta)\mathrm{artanh}(\sin\eta)]$ and the alignment can be calculated by integration over the detector angle $\eta$
\begin{equation}
    \langle\cos^2\theta\rangle=\frac{\int^{2\pi}_0w(\eta)f(\eta)d\eta}{\int^{2\pi}_0f(\eta)d\eta}.
\end{equation}

The extracted experimentally measured alignment is shown in figure \ref{fig:alignment-orientation} b) as a function of the laser detuning. We compare this to simulations of the alignment $\langle\cos^2\theta\rangle$ directly from the previously simulated three dimensional angular distributions. 
The measured data follow the simulated values, including a reverse in the trend for higher detunings. Besides a tendency of the experiment to smaller alignment values this demonstrates a good level of quantitative agreement. Our results demonstrate that photoassociation in weak electric fields is a superbe tool to create and control alignment in ultracold Rydberg molecules.\\
When it comes to orientation, the situation is more difficult. It cannot be extracted directly from our detector images, since they contain a point symmetry due to the swapping of Rydberg and ground-state atom during the state-changing collision process. Nevertheless, our results provide indirect evidence of molecular orientation, provided the angular distribution is narrow enough. The interaction term $-\vec{d}\cdot\vec{F}=-dF\cos\theta$ gives rise to pendular states with nonzero orientation $\langle\cos\theta\rangle$, and our model predicts particularly strong orientation for the states addressed at negative detuning. In order to be able to provide information about the orientation we make use of the approximation $\langle\cos\theta\rangle\approx\langle|\cos\theta|\rangle$, which is valid if the portion of the angular probability density that points in the direction opposite to the electric field is close to zero. In other words, all ions that arrive at the side of the detector opposite to the field direction stem from the state-changing collision swapping process and not from the initial molecular orientation. For $\Delta=\SI{-10}{\mega\hertz}$ the deviation between $\langle\cos\theta\rangle$ and $\langle|\cos\theta|\rangle$ is $\SI{2.5}{\percent}$ according to our theoretical model. For $\Delta=\SI{-20}{\mega\hertz}$ it is considerably less. We can therefore experimentally determine the orientation for these two measurements under the above assumption. We follow the same procedure as for the alignment with the weighting function $w(\eta)=\cos^2\eta$. The results shown in figure \ref{fig:alignment-orientation} show good agreement with the numerical simulation and support the interpretation that the underlying molecular ensemble shows true orientation.

Our results demonstrate that the angular localization of trilobite Rydberg molecules can be controlled by a combination of weak electric fields and spectroscopic state selection. This parameter range opens many perspectives for further manipulating the Rydberg molecules. Going to the nK temperature regime would allow to excite individual pendular states \cite{niederprum_observation_2016} and measure the corresponding angular distribution state-resolved. Interestingly, for electric fields about $\SI{5}{\volt\per\centi\meter}$ the energetic splitting of pendular states would be on the same order as the splitting of vibrational states. That makes the study of rovibrational dynamics possible \cite{gonzalez-ferez_rovibrational_2004, gonzalez-ferez_electric-field-induced_2005, gonzalez-ferez_rovibrational_2006, gonzalez-ferez_giant_2011}. Moreover, the small rotational constant in the range of tens of kHz, the small vibrational level spacing in the range of tens of MHz in combination with a large electric dipole moment, make direct rf excitation of vibrational, rotational and rovibrational wave packets possible.\\
\newline
We would like to thank Peter Schmelcher, Matthew T. Eiles and Thomas Niederprüm for helpful discussions. This project is funded by the German science foundation DFG, project numbers 460443971 and INST 248/268-1. \\

\bibliographystyle{apsrev4-2}
\bibliography{references}

\vspace{-2mm}

\end{document}